\pdfoutput=1
\RequirePackage{xr-hyper}
\documentclass[9pt,twocolumn]{extarticle}
\usepackage[letterpaper,textwidth=6.75in,textheight=9.1in,columnsep=0.22in,centering]{geometry}
\usepackage[T1]{fontenc}
\usepackage{amsmath,amsthm}
\usepackage{newpxtext,newpxmath}
\usepackage{microtype}
\usepackage[dvipsnames]{xcolor}
\usepackage[backend=biber,style=phys,sorting=none,url=false,eprint=false,maxcitenames=2,maxbibnames=10,
  abbreviate=false]{biblatex}
\usepackage[font=small,labelfont=bf,labelsep=period]{caption}
\usepackage[colorlinks,linkcolor=MidnightBlue,citecolor=MidnightBlue,urlcolor=MidnightBlue]{hyperref}
\usepackage{titlesec}

\titleformat{\section}{\normalfont\centering\scshape}{\thesection.}{0.5em}{}
\titlespacing*{\section}{0pt}{2.0ex plus .5ex minus .2ex}{1.0ex plus .2ex}
\titleformat{\subsection}{\normalfont\bfseries}{\thesubsection.}{0.5em}{}
\titlespacing*{\subsection}{0pt}{1.6ex plus .5ex minus .2ex}{0.6ex plus .2ex}
\titleformat{\subsubsection}[runin]{\normalfont\itshape}{\thesubsubsection.}{0.5em}{}[.]
\titlespacing*{\subsubsection}{0pt}{1.2ex plus .4ex minus .2ex}{0.5em}

\makeatletter
\RenewDocumentEnvironment{abstract}{+b}{\gdef\arxiv@abstract{#1}}{}
\def\arxiv@authorline{}
\def\arxiv@affiliations{}
\def\arxiv@email{}
\def\maketitle{\twocolumn[{\centering
  \vspace*{6pt}
  {\LARGE\bfseries\@title\par}\vskip 12pt
  {\large\arxiv@authorline\par}\vskip 6pt
  {\footnotesize\itshape\arxiv@affiliations\par}\vskip 3pt
  {\footnotesize Correspondence: \href{mailto:\arxiv@email}{\arxiv@email}\par}\vskip 14pt
  \begin{minipage}{0.88\textwidth}\small\setlength{\parindent}{1em}%
    \noindent\textsc{Abstract.}\enskip\arxiv@abstract\par\vskip 6pt
    \noindent\arxivkeywords\par
  \end{minipage}\par\vskip 12pt
  {\color{black!35}\rule{\textwidth}{0.4pt}}\par\vskip 14pt}]%
  \thispagestyle{plain}}
\makeatother

\makeatletter
\newcommand\arxivauthors{%
  \gdef\arxiv@authorline{Andreas Buttensch\"{o}n\textsuperscript{1},\enskip
    Paul van Liedekerke\textsuperscript{2},\enskip Dirk Drasdo\textsuperscript{3}}%
  \gdef\arxiv@affiliations{%
    \textsuperscript{1}Department of Mathematics and Statistics, University of Massachusetts Amherst, Amherst, MA, USA\\
    \textsuperscript{2}BionamiX group, Department Data Analysis and Mathematical Modelling, Ghent University, Gent,
      Belgium\\
    \textsuperscript{3}Inria Saclay -- \^{I}le-de-France, Campus de l'\'{E}cole Polytechnique, 91120 Palaiseau,
      France}%
  \gdef\arxiv@email{andreas.buttenschoen@umass.edu}%
}
\makeatother

\makeatletter\def\input@path{{arxiv/}}\makeatother
\makeatletter

\def\documentclass{\@ifnextchar[\arxiv@gobblecls{\arxiv@gobblecls[]}}
\def\arxiv@gobblecls[#1]#2{}

\def\jname#1{}
\def\Journal#1{}
\def\subject#1{}
\def\arxiv@keywords{}
\def\arxiv@corres{}
\long\def\corres#1{\gdef\arxiv@corres{#1}}

\newif\ifarxivmarkup

\def\arxiv@fmtext{}
\NewDocumentEnvironment{fmtext}{+b}{\gdef\arxiv@fmtext{#1}}{}

\long\def\arxiv@decl#1#2{\ifx\relax#2\relax\else
  \par\vskip4pt\noindent{\small\textbf{#1.}\enskip#2}\par\fi}
\AtBeginDocument{%
  \def\ethics{\@gobble}%
  \def\competing{\@gobble}%
  \def\dataccess{\@gobble}%
  \def\aiuse{\@gobble}%
  \def\aucontribute{\@gobble}%
  \def\funding{\arxiv@decl{Funding}}%
  \def\ack{\arxiv@decl{Acknowledgements}}%
  \def\disclaimer{\@gobble}%
}

\AddToHook{begindocument/end}{%

  \def\author#1{\arxivauthors}%
  \def\address#1{}%
  \def\keywords#1{\gdef\arxiv@keywords{#1}}%
  \ifarxivmarkup\else
    \providecommand\revold{}\renewcommand\revold[1]{}%
  \fi
}

\providecommand\arxiv@aftertitle{}
\long\def\arxiv@figheader[#1]{\begin{figure*}[tp]\def\captionof##1{\caption}#1\end{figure*}}
\def\arxiv@twocolumn{\@ifnextchar[\arxiv@figheader\relax}
\AddToHook{begindocument/end}{%
  \let\arxiv@maketitle\maketitle
  \def\maketitle{\arxiv@maketitle\arxiv@aftertitle\arxiv@fmtext\global\let\twocolumn\arxiv@twocolumn}%
}

\def\arxivkeywords{\ifx\arxiv@keywords\@empty\else\textit{Keywords:} \arxiv@keywords\fi}

\makeatother

\RequirePackage{xr-hyper}
\documentclass[openacc]{rsproca_new}
\usepackage{stfloats}
\usepackage{multicol}
\usepackage{physics}
\usepackage{mathtools}
\usepackage{mathrsfs}
\usepackage{bm}
\usepackage{enumitem}
\usepackage[normalem]{ulem}
\usepackage{pifont}
\usepackage[dvipsnames]{xcolor}

\usepackage{float}
\usepackage{graphicx}
\graphicspath{{figures/}}

\usepackage{tabularx}
\usepackage{booktabs}
\usepackage{dcolumn}
\usepackage{bm}
\usepackage{tikz}

\usepackage{color}
\usepackage{physics}
\usepackage{amsbsy,amsmath,amsthm,amsfonts,mathrsfs}
\usepackage{xspace}

\newcommand{\avg}[2][]{\mathbb{E}_{#1}\!\left[#2\right]}

\newcommand{\revold}[1]{\sout{#1}}

\DeclareMathOperator{\sinc}{sinc}

\newcommand{\lb}{\left(}
\newcommand{\rb}{\right)}
\newcommand{\lcb}{\left\{\, }
\newcommand{\rcb}{\,\right\} }
\newcommand{\lsb}{\left[\, }
\newcommand{\rsb}{\,\right] }

\theoremstyle{definition}

\usepackage{etoolbox}
\AtBeginEnvironment{proof}{\small\setlength{\parindent}{0pt}\setlength{\listparindent}{0pt}%
  \setlength{\parskip}{0.5ex plus 0.2ex}}

\jname{rsif}
\Journal{J R Soc Interface\ }

\hypersetup{pdftitle={A Mathematical Model of Cell Navigation Through Confining Matrix via Protrusion-Based
    Mechanosensing}, pdfauthor={Andreas Buttensch\"{o}n, Paul van Liedekerke, Dirk Drasdo},
    pdfkeywords={cell migration, directional bias, biophysical modeling, dynamical systems}}

\begin{document}


\title{A Mathematical Model of Cell Navigation Through Confining Matrix via Protrusion-Based Mechanosensing}

\author{Andreas Buttensch\"{o}n$^{1}$, Paul van Liedekerke$^{2}$, Dirk Drasdo$^{3}$}

\address{$^{1}$Department of Mathematics and Statistics, University of Massachusetts Amherst, Amherst, MA, USA\\
$^{2}$BionamiX group, Department Data Analysis and Mathematical Modelling, Ghent University, Gent, Belgium \\
$^{3}$Inria Saclay -- \^{I}le-de-France, B\^{a}timent Alan Turing, 1 rue Honor\'{e} d'Estienne d'Orves, Campus de l'\'{E}cole Polytechnique, 91120 Palaiseau, France}

\subject{biophysics, biomechanics, mathematical modeling}

\keywords{cell migration, directional bias, biophysical modeling, dynamical systems}

\corres{Andreas Buttensch\"{o}n\\
\email{andreas.buttenschoen@umass.edu}}

\vspace{2mm}
\begin{abstract}
Matrix walls confine the body of a migrating cell but not its protrusions, which generate traction and
sense the matrix. We model each protrusion as a motor contracting against an adhesion that releases under load. The
cell turns toward the mean direction of its protrusions, each weighted by a mechanosensor such as its force,
contraction speed or power. The selectivity sets how strongly the cell favors the protrusions with the largest
mechanosensor. From the mean field of the protrusion population we derive criteria for its path at a
junction, in a channel and at a corner. The mechanosensor, the selectivity and the response of the adhesions to load
determine this path. For example, a cell that senses power turns away from a wall once its selectivity is sharper than a
critical value, whereas a cell that senses force stays at the wall. At a junction with one softer arm, a second critical selectivity determines the
arm the cell turns into. Near the critical selectivity the turn is random when the protrusions are few, and
identical cells can take different paths. The mean field and its leading correction predict how often each path is
taken.
\end{abstract}

\begin{fmtext}
\section{Introduction}

Mesenchymal cells cross three-dimensional (3D) extracellular matrices (ECM) in morphogenesis, in wound healing
and in the invasion of tumor cells into the surrounding tissue~\cite{Friedl2009-qc,Yamada2019}. The matrix they cross is a
mesh of pores, channels, corners and dead ends rather than an open medium, and its stiffness is uneven. 
Its openings are narrow enough to confine the cell body to channels~\cite{Wolf2013-zt,Zanotelli2019}.
The walls of these channels are porous, allowing protrusions to reach through them. A protrusion may attach
where the cell body cannot follow, or where the matrix is too soft to resist its pull. Attachment alone does not
distinguish an open direction from a blocked one.

The polarization of a cell, the
front-to-rear orientation of its cytoskeleton that the GTPases Rac and Rho maintain~\cite{Maree2006,Mori2008},
determines where it forms new protrusions~\cite{Lin2012,Welf2012}. Each protrusion generates traction on its
own~\cite{Legant2010} and senses the matrix locally~\cite{Plotnikov2012,Doyle2015}. In 3D matrices, fibroblasts pull
hardest near the tips of their long, stable extensions~\cite{Legant2010} and drag the nucleus and the cell body
behind a contracting front~\cite{Petrie2014,Doyle2021}. The cell combines what its
protrusions sense into a steering signal that turns its polarization, and mesenchymal cells do so by a competition
among their protrusions~\cite{Welf2012}. To steer, a cell must turn its polarization toward an open direction and generate
a net traction force in that direction. The information for the turn comes from what its protrusions sense as
they pull.

\end{fmtext}

\maketitle

\twocolumn
\begin{figure*}[htbp]
\centering
\includegraphics[width=0.95\textwidth]{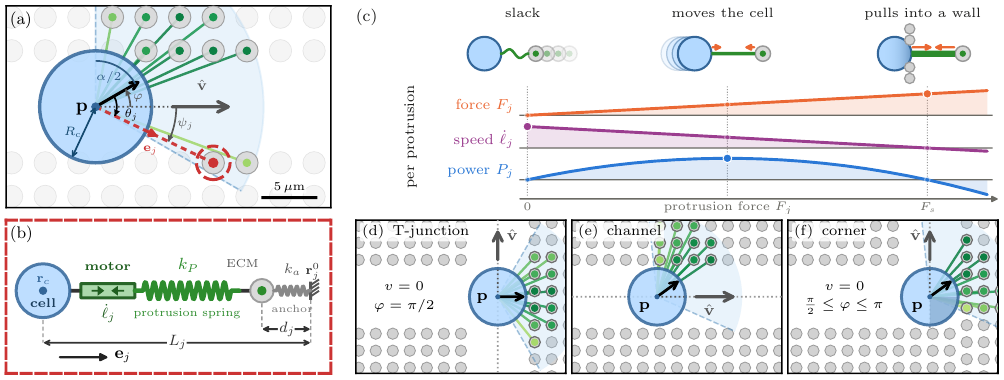}
\caption{The model and the three geometries.
    (a) A polarized cell in a channel of the matrix, moving along $\hat{\vb v}$. Its protrusions, the lines to nodes
    of the matrix, form in the cone (shaded) of opening angle $\alpha$ about the polarization $\vb p$. The angles run
    clockwise from $\hat{\vb v}$: $\varphi$ to $\vb p$ and $\psi_j$ to the direction $\vb e_j$ of protrusion $j$
    (dashed), and $\theta_j = \psi_j - \varphi$.
    (b) A protrusion. A motor and a spring pull on its node of the matrix, which an anchor spring holds at the
    anchor $\vb{r}_j^0$.
    (c) Three candidate mechanosensors, the force, contraction speed and power of a protrusion, against its force. From left to
    right the protrusion is slack, moves the cell and pulls into a wall. The dots mark where each is largest.
    (d--f) The three geometries. The walls leave the cell one line to move along (dotted), along $\hat{\vb v}$.
    At a T-junction (d) the cell is pinned against the end wall, $\varphi = \pi/2$. In a channel (e) the cell moves along it, $\varphi = 0$ or $\pi$, or is pinned, $\varphi = \pi/2$. At a corner (f)
    it is at rest for every polarization in the shaded range. Turned toward the exit, as drawn, it creeps along the end wall. A junction with one
    soft arm is shown in Fig.~\ref{fig:soft-arm}(a).
}
\label{fig:model}
\end{figure*}

Models of cell migration differ in how they couple the polarization to the protrusions. Models of active
particles and of cells postulate an alignment of the polarization with the
velocity~\cite{Szabo2006,Dauchot2019,Baconnier2025}, and models of confined migration postulate protrusions whose
growth depends on the geometry~\cite{Flommersfeld2024}. Others infer the dynamics of the polarization from tracked
cells~\cite{Brueckner2019,Brueckner2022}. In mechanical models, stick-slip of a molecular clutch polarizes a
spreading cell~\cite{Sens2020}, and competing protrusions make the polarization oscillate at a
junction~\cite{Ron2024}. Here the coupling follows from the mechanics of each protrusion.

We build a minimal model of a cell and its protrusions (Fig.~\ref{fig:model}(a,b)). Each protrusion is a
motor-driven spring held to the matrix by an adhesion that releases under load. The polarization turns toward the
mean direction of the protrusions, each weighted by a mechanosensor such as its force, its contraction speed or
its power (Fig.~\ref{fig:model}(c)). The selectivity sets how strongly the mechanosensor weights a
protrusion. From the mean field of the model we derive criteria for the path of the cell at a junction, in a channel
and at a corner. They show how the mechanosensor, the selectivity and the response of the adhesions to load determine
this path. An agent-based simulator confirms them. The model makes testable predictions. Adhesions that reinforce
near stall, which help cells pull on flat substrates~\cite{Elosegui-Artola2016}, hinder the turn. At a junction with
one softer arm the two arms compete for the polarization, and the arm the cell turns into depends on its
mechanosensor. Near a critical selectivity identical cells take different paths, so variability in path choice need
not reflect differences between cells.

\section{Confined cell migration model}
For mathematical convenience the model is planar. The cell, its protrusions and the matrix all lie
in one plane. The cell has a center $\vb{r}_c$, a fixed radius $R_{\rm c}$ and a
polarization $\vb{p}$, the unit vector about which it forms protrusions~\cite{Buttenschoen2020}.
It has $N$ protrusions. Also for convenience, a new protrusion attaches on the arc of a cone about
$\vb{p}$, at a fixed reach from the cell center (Fig.~\ref{fig:model}(a)). We do not resolve the fibers of the matrix.
A protrusion attaches to the matrix at its tip and pulls on it. There we
represent the matrix by a node. An anchor spring of stiffness $k_a$ connects the node to a fixed anchor
(Fig.~\ref{fig:model}(a,b)). This spring and the drag of the node represent the local stiffness and viscous
resistance of the matrix. The ECM nodes are not connected, so that the protrusions interact only through the
cell. In every geometry we consider, the walls of the matrix confine the cell body
and leave it at most one line to move along (Fig.~\ref{fig:model}(d--f)).

\subsection{The equation of motion}

A protrusion $j$ pulls the cell center with the force $F_j \geq 0$ along the unit vector
$\vb{e}_j$ toward its anchor $\vb{r}_j^0$ (Fig.~\ref{fig:model}(a,b)). The cell moves along its line, which we take as the x-axis
with unit vector $\hat{\vb{v}}$, at the signed speed $v$, so that $\dot{\vb{r}}_c = v \hat{\vb{v}}$. We measure
every angle clockwise from $\hat{\vb{v}}$ and write $\psi_j$ for the angle of $\vb{e}_j$. Since a hard wall pushes only perpendicular
to $\hat{\vb{v}}$, the walls exert no force along $\hat{\vb{v}}$. The cell is overdamped, and with
$\gamma_{\rm cell}$ its drag, its force balance along $\hat{\vb{v}}$ is given by
\begin{equation}\label{eq:traction}
    \gamma_{\rm cell} v = \sum_{j = 1}^{N} F_j\cos\psi_j.
\end{equation}

Each protrusion pulls only along its direction $\vb{e}_j$, so that its mechanics is one-dimensional
(Fig.~\ref{fig:model}(b)). As the cell moves, both the distance $L_j = \norm*{\vb{r}_j^0 - \vb{r}_c}$ from the
cell center to the anchor and the direction $\vb{e}_j$ change.
The protrusion pulls its node toward the cell, to $\vb{r}_j^0 - d_j \vb{e}_j$, against
the drag $\gamma_E$ of the node and its anchor spring, so that
\begin{equation}
    \gamma_E \skew{3}\dot{d}_j = F_j - k_a d_j.
\end{equation}
The protrusion itself is a linear spring of stiffness $k_P$ between the cell center and the node, and its
motor shortens the rest length of this spring. It forms unstressed, with a rest length equal to its reach
$L_{0,j}$, the distance to its anchor at formation. Once the motor has drawn it in by $\ell_j$, its rest length
is $L_{0,j} - \ell_j$. The protrusion has the length $L_j - d_j$, and its force is
\begin{equation}
    F_j = k_P \lb L_j - d_j - (L_{0,j} - \ell_j) \rb_{+},
\end{equation}
where $\lb x\rb_{+} = \max\lb x, 0\rb$ denotes the positive part, so that a protrusion pulls but never pushes.
Each protrusion, with its anchor spring, is thus a two-spring model of a focal adhesion~\cite{Schwarz2006}.
Here $N$ of them are coupled through the force balance~\eqref{eq:traction} of a moving cell.

The motor represents the many myosin motors that pull on a protrusion.
It draws the rest length in at the speed $v_0$ when it carries no load and stops at the stall force $F_s$. In between we assume that it follows the linear
force-velocity relation of Hill type~\cite{Howard2001,Schwarz2006,Keener2009}, as in models of filopodia in 3D fiber
networks~\cite{Kim2015},
\begin{equation}\label{eq:contraction}
    \dot{\ell}_j = v_0\lb 1 - \frac{F_j}{F_s}\rb.
\end{equation}
We assume that the relation also holds above stall. There the load pulls the motor backward and the protrusion
lengthens. This happens to a protrusion whose anchor lies behind the cell.

\begin{figure*}[tbp]
\centering
\includegraphics[width=0.95\textwidth]{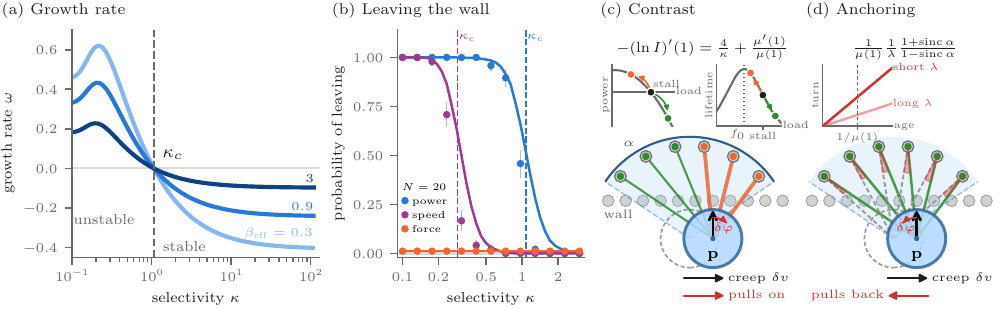}
\caption{The stability of the pinned state at a T-junction. (a) The largest growth rate of the pinned state against
the selectivity at three drags. (b) The probability that a cell started at the end wall leaves it, for the
power, the contraction speed and the force as mechanosensor at $N = 20$ protrusions. Points: the agent-based simulator, 48 runs each. Lines: the
backward equation of the steering law~\eqref{eq:steering} (Appendix~\ref{sec:si-outcome}). Dashed: the critical selectivity
$\kappa_c$ of each mechanosensor. The force has none. (c, d) A creep $\delta v$ of a cell pinned against a wall. (c) The contrast~\eqref{eq:contrast-power}. The creep
relaxes the protrusions that point along it (orange) and loads those that point against it (green), and $\vb p$ tilts
toward the creep. Insets: the power and the lifetime of a protrusion against its load. (d) The anchoring. Until they
release, the protrusions pull back against the creep, and $\vb p$ tilts back. Inset: the anchoring for a short and a
long reach. The release is catch-slip and slowest at the load
$f_0$ (Appendix~\ref{sec:si-units}). Parameters as in Table~\ref{tab:si-parameters}.
}
\label{fig:tjunction}
\end{figure*}

\subsection{The steering signal}

We represent the competition between the protrusions by a vote. Each protrusion $j$ carries a weight $w_j > 0$,
and the polarization relaxes on the time $\tau_{\rm pol}$ toward the weighted mean $\bar{\vb e}$ of the
directions of the protrusions,
\begin{equation}
    \bar{\vb e} = \sum_j w_j\vb e_j \Big/ \sum_k w_k,\
    \tau_{\rm pol}\dot{\vb p} = \lb \mathbb{I} - \vb p \otimes\vb p \rb \bar{\vb{e}}.
\end{equation}
Since the projection keeps $\vb{p}$ a unit vector, only the component of $\bar{\vb{e}}$ across $\vb{p}$
turns it. We write $\varphi$ for the angle of $\vb p$ with the x-axis and $\theta_j = \psi_j - \varphi$ for
the angle of protrusion $j$ from $\vb p$. The sine of $\theta_j$ is the lever of the protrusion on the
polarization. The polarization angle then obeys
\begin{equation}\label{eq:varphi}
    \tau_{\rm pol}\dot{\varphi} = \frac{\sum_j w_j \sin\theta_j}{\sum_k w_k}.
\end{equation}
We call the right-hand side the \emph{steering signal}.
The normalization by the total weight stands for the competition between the protrusions, which acts through a
shared pool of polarity proteins or the tension of the membrane~\cite{Mori2008,Houk2012}. In
fibroblasts PI3K signaling mediates this competition and stabilizes some protrusions against
others~\cite{Weiger2010,Welf2012}.

Two modeling choices remain, the mechanical quantity that a protrusion senses and how this quantity sets its
weight. We call the quantity the \emph{mechanosensor} of the protrusion. Evidence that a
protrusion can sense its mechanics comes from adhesions, which sense rigidity through their own force
fluctuations~\cite{Plotnikov2012}, and from models in which filopodia sense the stiffness of a 3D matrix from
the force and displacement at their tips~\cite{Kim2018}. We take the power of the motor, which loads the
springs of the two-spring model~\cite{Schwarz2006}, as the mechanosensor
(Fig.~\ref{fig:model}(c)),
\begin{equation}
    P_j = F_j \dot{\ell}_j = P(F_j),\
    P(F) = F v_0 \lb 1 - \frac{F}{F_s}\rb.
\end{equation}
The power vanishes for a slack protrusion, $F = 0$, and for a stalled one, $F = F_s$. Between them
it peaks at $F = F_s / 2$, with the value $P_{\rm max} = F_s v_0/4$, and above stall it is negative.
The weights are exponentials of the power, so that the vote is a softmax,
\begin{equation}\label{eq:softmax}
    w_j = w(F_j),\
    w(F) = e^{P(F) / P_{\kappa}}.
\end{equation}
The exponential stands for the local positive feedback by which the signaling stabilizes a protrusion.
Any positive function $g$ that increases with the power could serve as the weight, $w_j = g(P_j)$. Only the
exponential makes the ratio of two weights depend on the difference of their powers alone, so that a protrusion
needs no absolute calibration. We call $P_\kappa$, which has the units of a power, the \emph{selectivity}. The
selectivity is broad when $P_\kappa$ is large, and every protrusion then has nearly the same weight. It is sharp when
$P_\kappa$ is small, and the most powerful protrusion then dominates. The power enters the weight only as a
function of the force. Another mechanosensor $X(F)$ replaces $P(F)$ in the weight~\eqref{eq:softmax}, and we compare
the power with the force and the contraction speed of the protrusion (Fig.~\ref{fig:model}(c)).

\subsection{The population of protrusions}

Each protrusion has a life cycle of birth, pulling and release, and its age $a_j$ is the time
since its birth. We do not model how a protrusion extends by actin polymerization, since the tip of a growing
extension exerts less traction than the region just behind it~\cite{Legant2010} and the leading edge stops
protruding while the cell pulls on the matrix~\cite{Doyle2021}. A cone of directions and a reach stand in for the
extension. Cells form protrusions largely at random~\cite{Andrew2007,Welf2012}. We draw the direction
$\psi_0$ of a new protrusion from the density $s(\psi_0; \varphi)$, which is uniform on the cone of opening angle
$\alpha$ about $\vb{p}$. We assume that the matrix offers a
node wherever a protrusion attaches, so that every protrusion has the same reach, $L_{0,j} = L_0$. 
At birth the node rests at its anchor and the motor has drawn nothing in, $d_j = 0$ and $\ell_j = 0$.

The protrusion then pulls until its adhesion to the node releases. Each adhesion releases independently of
the others, at a rate $\mu(F_j)$ set by its load. Our theory holds for any release rate that is positive and
smooth in the load. Common models of molecular adhesion are the slip bond, the catch bond and combinations of the
two~\cite{Pereverzev2005}. A slip bond releases faster the harder it is pulled, and a catch bond more slowly.
We call a release slip-like at a load where $\mu' > 0$ and catch-like where $\mu' < 0$. Focal adhesions
have been modeled as clusters of catch-slip bonds, which are catch-like at moderate loads and slip-like at large
ones~\cite{Novikova2013,Rens2020}. Our examples use such a catch-slip release (Fig.~\ref{fig:tjunction}).

A released protrusion is replaced immediately, so that the cell always has $N$ protrusions. 
The population thus consists of $N$ renewal cycles, and the only randomness is in the
directions of the births and the times of the releases. The agent-based simulator integrates this
model as described, for a cell with $N$ protrusions (Appendix~\ref{sec:si-numerics}).

The weight and the release enter the steering together. A protrusion at a steady load $F$ has the
weight $w(F)$~\eqref{eq:softmax} and holds for the time $1/\mu(F)$ on average. We call the
product of the two its \emph{influence},
\begin{equation}\label{eq:influence-def}
    I(F) = \frac{w(F)}{\mu(F)}.
\end{equation}
Whether a cell at rest against a wall turns away from it depends on how the influence changes near the stall force.

\begin{figure*}[htb]
\centering
\includegraphics[width=0.95\textwidth]{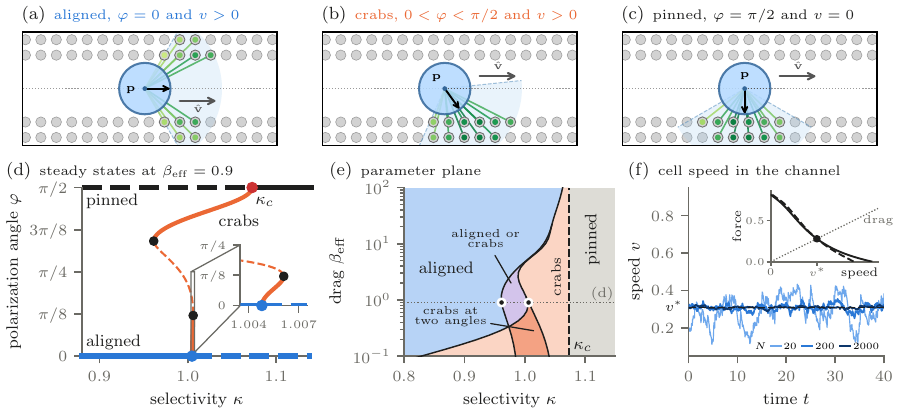}
\caption{The steady states of a cell in a channel. (a--c) The three kinds of steady state, named in the color of
their lines in (d). (d) The polarization angle of the steady states against the selectivity, solid where stable and dashed where unstable. Discs: the crabbing instability (blue), the
saddle-nodes (black) and the critical selectivity $\kappa_c$ (red). Inset: the window just above the crabbing
instability. (e) Each region is named by its stable states. The discs are the saddle-nodes of (d), at its drag
(dotted). (f) The speed of the aligned cell in the agent-based simulator at three numbers of protrusions $N$, about
the mean-field speed $v^*$. Inset: the traction (solid), the speed law~\eqref{eq:speed-law} (dashed) and the drag
(dotted) cross at $v^*$. The release of Fig.~\ref{fig:tjunction}, parameters as in Table~\ref{tab:si-parameters}.
}
\label{fig:channel}
\end{figure*}

\subsection{The mean-field model}

We measure length in the cell diameter $2R_{\rm c}$, speed in the motor speed $v_0$ and force in the stall
force $F_s$. These three scales fix every other unit. Time is measured in the time $\tau_0$ in which an unloaded
motor contracts by one cell diameter, and power in the peak power $P_{\rm max}$ of a protrusion. From here on we write
every quantity in these units. Besides the opening angle $\alpha$ of the cone, the release law and two
numbers for the springs (Appendix~\ref{sec:si-units}), the model has five dimensionless numbers,
\[
    \varepsilon = \frac{\tau_F}{\tau_0},\
    \lambda = \frac{L_0}{2R_{\rm c}},\
    \beta_{\rm eff} = \frac{\gamma_{\rm cell}v_0}{NF_s},\
    \tau = \frac{\tau_{\rm pol}}{\tau_0},\
    \kappa = \frac{P_\kappa}{P_{\rm max}}.
\]
These are the loading time $\varepsilon$, the reach $\lambda$, the drag $\beta_{\rm eff}$ of the cell
against the joint stall force of its protrusions, the polarization time
$\tau$ and the selectivity $\kappa$. Here $\tau_F$ is the time in which a motor loads its protrusion and node to
stall, and $\varepsilon$ is the stretch of the springs at stall over the cell diameter, which is small,
$\varepsilon \ll 1$. In these units the stall force is one, and the force balance~\eqref{eq:traction} reads
\[
    \beta_{\rm eff}v = \frac{1}{N}\sum_{j = 1}^{N}F_j\cos\psi_j.
\]
We scale each mechanosensor by its largest value, $X(F) = 4F\lb 1 - F\rb$ for the power, $1 - F$ for the contraction speed and $F$
for the force, so that the selectivity $\kappa$ has the same meaning for all three. The derivations of this 
subsection are given in Appendices~\ref{sec:si-protrusion}, \ref{sec:si-population} and~\ref{sec:si-steady}.

The protrusions interact only through the speed and the polarization angle of the cell. Given these two, their
$N$ renewal cycles are independent~\cite{Diekmann2003}, and as $N$ grows, the density $\rho(a, \psi_0, t)$ of 
their ages $a$ and directions of formation $\psi_0$ tends to a solution of the McKendrick equation of age-structured
populations~\cite{GurtinMacCamy1974},
\begin{equation}\label{eq:population}
    \begin{gathered}
    \partial_t\rho + \partial_a\rho = -\mu\lb F\rb\rho,\\
    \rho\lb 0, \psi_0, t\rb = R(t)s\lb\psi_0; \varphi(t)\rb.
    \end{gathered}
\end{equation}
The protrusions age at unit rate and release at the rate set by their load. New ones form at age zero, at the
rate $R$ that keeps their number fixed. Their directions $\psi_0$ are drawn from the density $s$. 
A quantity $Q(a, \psi_0)$ carried by a protrusion averages over the density to
\[
    \avg[\rho]{Q} = \int_0^\infty\int Q(a, \psi_0)\rho(a, \psi_0, t)\dd{\psi_0}\dd{a},
\]
and such averages close the McKendrick equation into the \emph{mean-field model},
\begin{equation}\label{eq:mean-field}
    \begin{pmatrix}
        1 \\ \beta_{\rm eff}v \\ \tau\avg[\rho]{w(F)}\dot\varphi
    \end{pmatrix}
    =
    \begin{pmatrix}
        \avg[\rho]{1} \\ \avg[\rho]{F\cos\psi} \\ \avg[\rho]{w(F)\sin\theta}
    \end{pmatrix}.
\end{equation}
At a fixed speed $v$ and polarization angle $\varphi$ the McKendrick equation has an explicit steady density
$\rho^*$. Its traction and its signal,
\[
    \mathcal T(v, \varphi) = \avg[\rho^*]{F\cos\psi},\
    \Phi(v, \varphi) = \frac{\avg[\rho^*]{w(F)\sin\theta}}{\avg[\rho^*]{w(F)}},
\]
are functions of $v$ and $\varphi$ alone. A steady state of the cell satisfies the force balance with a
vanishing signal,
\begin{equation}\label{eq:held}
    \beta_{\rm eff}v = \mathcal T(v, \varphi),\
    \Phi(v, \varphi) = 0.
\end{equation}
The force balance gives the speed $v(\varphi)$, and the steady states of the cell
are the zeros of the signal along $v(\varphi)$.
We linearize about a steady state, as in the stability theory of structured population
models~\cite{Diekmann2007,Diekmann2010}, with the ansatz
\[
    (\rho, R, v, \varphi) = (\rho^*, R^*, v^*, \varphi^*) + (\delta\rho, \delta R, \delta v, \delta\varphi)e^{\omega t}.
\]
Along its characteristics the linearized McKendrick equation gives $\delta\rho$ as the sum of the changes
$\rho_R$, $\rho_v$ and $\rho_\varphi$ per unit of $\delta R/R^*$, $\delta v$ and $\delta\varphi$.
The mean-field model~\eqref{eq:mean-field} then becomes linear in the amplitudes
$\vb u = \lb\delta R/R^*, \delta v, \delta\varphi\rb$,
\begin{equation}\label{eq:Du}
    \begin{gathered}
    D(\omega)\vb u = 0,\
    D(\omega) = \Gamma(\omega) - Z(\omega),\\
    Z(\omega) = \operatorname{diag}\lb 0, \beta_{\rm eff}, \tau\omega\avg[\rho^*]{w(F)}\rb.
    \end{gathered}
\end{equation}
The \emph{protrusion response} $\Gamma$ holds the change of the number, the traction and the vote per unit change of
each amplitude. The \emph{cell resistance} $Z$ holds the drag and the polarization time. The growth rates are the
roots of $\det D(\omega)$. The growth rate enters $D$ nonlinearly, so that~\eqref{eq:Du} is a nonlinear eigenvalue problem.
Since the polarization time enters only through $\tau\omega$, 
the parameters at which a real growth rate crosses zero do not depend on it.

\section{Navigation in confining geometries}

We take the geometries of Fig.~\ref{fig:model}(d--f) in turn: the T-junction, where the cell must turn away
from a wall, the channel, where it must follow the walls, and the corner, where it must do both. 
The criterion we derive at the T-junction is the basis for the analysis of the channel and the corner. Last, we return to the T-junction
with arms of different stiffness and ask which arm the cell turns into (Fig.~\ref{fig:soft-arm}(a)).

\subsection{The T-junction and the turning instability}

A cell that arrives at a T-junction meets the wall opposite the incoming arm, which we call the \emph{end wall}.
A cell polarized into the end wall comes to rest against it (Fig.~\ref{fig:model}(d)). We call this the \emph{pinned state}, 
with $v^* = 0$ and $\varphi^* = \pi/2$. It is a steady state of the mean-field model~\eqref{eq:mean-field} for any parameters, 
and the cell turns into one of the arms only if it is unstable.

To determine whether the pinned state is stable, we solve the nonlinear eigenvalue problem~\eqref{eq:Du} for its growth rates $\omega$.
At rest every protrusion has the same load and the same release rate. Then~\eqref{eq:Du}
reduces to two coupled equations. One describes a perturbation $\delta v$ of the speed of the cell along the wall, which we call a
\emph{creep}. The other describes a perturbation $\delta\varphi$ of its polarization. Fig.~\ref{fig:tjunction}(a) shows the 
largest growth rate against the selectivity $\kappa$ at three drags. The pinned state is unstable for 
$\kappa$ less than $\kappa_c$, the \emph{critical selectivity}, which is the same at every drag. 
We call this instability the \emph{turning instability}.

Since the loading time $\varepsilon$ is small, to leading order every protrusion of the pinned state is at stall
and has the same influence $I(1)$. The pinned state is unstable if and only if
\begin{equation}\label{eq:influence}
    \underbrace{-\frac{\dd \ln I}{\dd F}\bigg|_{F = 1}}_{\text{contrast}}
        >
    \underbrace{\frac{1}{\mu(1)}\frac{1}{\lambda}\frac{1 + \sinc\alpha}{1 - \sinc\alpha}}_{\text{anchoring}},
\end{equation}
with $\sinc\alpha = \sin\alpha/\alpha$. This holds at any drag $\beta_{\rm eff}$ and polarization time
$\tau$. Appendix~\ref{sec:si-pinned} gives it for any $\varepsilon$.

The two sides of the criterion are the two effects of a creep $\delta v$ along the wall
(Fig.~\ref{fig:tjunction}(c,d)).
First, the creep splits the protrusions into two groups. Those that point in its direction relax below stall,
and those that point against it are pulled beyond stall. Where the influence falls as the load approaches
stall, the relaxed protrusions gain influence and turn the polarization toward the creep
(Fig.~\ref{fig:tjunction}(c)). The contrast measures this gain. Second, every protrusion stays anchored where it
formed. As the cell moves, a protrusion comes to point behind it and turns the polarization back toward the wall
(Fig.~\ref{fig:tjunction}(d)). This anchoring is weak where the protrusions are short-lived or reach far, since they
then turn little before they release. It is strong in a narrow cone, where most protrusions 
point into the wall and the creep turns them most.

For weighting by power~\eqref{eq:softmax}, the contrast is
\begin{equation}\label{eq:contrast-power}
    -\frac{\dd \ln I}{\dd F}\bigg|_{F = 1} = \frac{4}{\kappa} + \frac{\mu'(1)}{\mu(1)}.
\end{equation}
The contrast has two terms. The first comes from the mechanosensor. It grows as $\kappa$ decreases, so that
a sharper selectivity favors the instability.
For a general weight $g$ it is $4g'(0)/g(0)$.
The second term comes from the release of the adhesions. Where the release is slip-like
at stall, $\mu'(1) > 0$, relaxing slows the release (Fig.~\ref{fig:tjunction}(c), insets). Where it is catch-like,
$\mu'(1) < 0$, relaxing speeds up the release, which stabilizes the pinned state 
(Fig.~\ref{fig:si-plane}). A fast and strongly slip-like release can also make the cell slide along the wall, but only where the
criterion~\eqref{eq:influence} already holds (Fig.~\ref{fig:si-sliding}).

With the contrast~\eqref{eq:contrast-power} of the power, the criterion~\eqref{eq:influence} gives two regimes.
If $\mu'(1)/\mu(1)$ alone outweighs the anchoring, the pinned state is unstable at every selectivity. Otherwise
it is stable at broad selectivities and unstable at those sharper than the critical selectivity
\begin{equation}\label{eq:kappa-c}
    \kappa_c = 4\mu(1)\lsb\frac{1}{\lambda}\frac{1 + \sinc\alpha}{1 - \sinc\alpha} - \mu'(1)\rsb^{-1},
\end{equation}
which contains neither the drag nor the polarization time, as in Fig.~\ref{fig:tjunction}(a). 
The growth rate is largest at an intermediate selectivity.

Weighting by force replaces the power in the weight~\eqref{eq:softmax} by the force. The
contrast~\eqref{eq:contrast-power} becomes
\[
    -\frac{\dd \ln I}{\dd F}\bigg|_{F = 1} = -\frac{1}{\kappa} + \frac{\mu'(1)}{\mu(1)}.
\]
The first term is now negative. The pinned state is therefore unstable only where the release alone makes it unstable, and a
sharper selectivity stabilizes it (Fig.~\ref{fig:tjunction}(b), dashed).
More generally, for a mechanosensor $X(F)$ the first term is $-X'(1)/\kappa$. One that falls with the
load at stall, such as the power or the contraction speed, has a critical selectivity proportional to its slope.

\begin{figure*}[htb]
\centering
\includegraphics[width=0.95\textwidth]{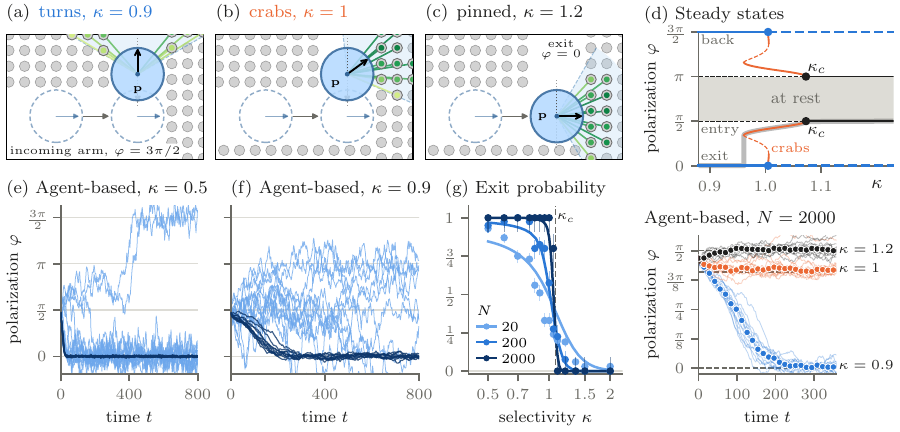}
\caption{A cell that reaches a corner (Fig.~\ref{fig:model}(f)). (a--c) A cell that arrives at the end wall turns
into the exit arm (a), crabs out along it (b) or stays pinned (c). The dashed outlines mark where it arrived and came
to rest, and the labels give the polarization along each arm. (d) Top: the polarization angles of the steady states
against the selectivity, solid where stable and dashed where unstable. The band holds the states at rest, and the
thick line is the state reached from the end wall. Bottom: the polarization in the agent-based simulator at
the selectivities of (a--c). Thin lines are runs, the points their median and the dashed lines the steady states.
(e, f) The polarization against time in the simulator, started at the end wall and turned slightly toward the exit,
at $N = 20$ (light) and $2000$ (dark). (g) The probability of leaving by the exit. Points: the simulator, 100, 40 and
10 runs at $N = 20$, $200$ and $2000$, with bars of one standard error. Lines: the backward equation of the steering
law~\eqref{eq:steering}. Parameters as in Table~\ref{tab:si-parameters}.
}
\label{fig:corner}
\end{figure*}

\subsection{The channel and the crabbing instability}

A cell in a channel (Fig.~\ref{fig:model}(e)) has three kinds of steady state (Fig.~\ref{fig:channel}(a--c)).
In the \emph{aligned state} (Fig.~\ref{fig:channel}(a)) the cell moves along the channel with its polarization
aligned with $\hat{\vb v}$, $\varphi^* = 0$ and $v^* > 0$. In the \emph{crabbing states}
(Fig.~\ref{fig:channel}(b)) it moves along the channel with its polarization tilted toward a wall,
$0 < \varphi^* < \pi/2$ and $v^* > 0$. In the pinned state (Fig.~\ref{fig:channel}(c)) it rests against a side
wall, $\varphi^* = \pi/2$ and $v^* = 0$, as at the T-junction. 
As there, the nonlinear eigenvalue problem~\eqref{eq:Du} gives the stability of each state
(Appendix~\ref{sec:si-channel}).

Figure~\ref{fig:channel}(d) shows the polarization angles of the steady states against the selectivity at one
drag. A cell with a sharp selectivity aligns with the channel, one with a broad selectivity stays pinned
against a wall, and in between the cell crabs. As the selectivity broadens, the aligned state becomes unstable
(blue disc), and the cell starts to crab with its polarization tilted toward a wall. We call this loss of
stability the \emph{crabbing instability}. The tilt of the polarization grows as the selectivity broadens
further, until at $\kappa_c$~\eqref{eq:kappa-c} the polarization points into the wall and the cell is pinned (red
disc). Near the crabbing instability there are two windows of bistability. From the left black disc to the blue
disc, the aligned state and a crabbing state at a large angle are both stable. From the blue disc to the right
black disc (inset), two crabbing states are stable, one at a small and one at a large angle. In both windows the
state the cell reaches depends on how it enters the channel.

Figure~\ref{fig:channel}(e) shows the stable states in the plane of the selectivity $\kappa$ and the drag $\beta_{\rm eff}$. Since
$\kappa_c$ does not depend on the drag, it is a vertical line in this plane. The crabbing instability moves with the drag. 
At large $\beta_{\rm eff}$ the cell starts to crab only close to $\kappa_c$. At small $\beta_{\rm eff}$ it 
starts to crab at sharper selectivities and crabs over a wider range of them. Of the two
windows of bistability, the one in which the cell aligns or crabs closes at large drags, whereas the one in
which it crabs at one of two angles widens as the drag falls.

In the mean field the aligned cell moves at a constant speed $v^*$, which is independent of $\kappa$. 
The traction $\mathcal T(v, 0)$ of the aligned cell
falls as its speed $v$ grows (Fig.~\ref{fig:channel}(f), inset). To leading order in
$\varepsilon$ the force balance~\eqref{eq:held} of the aligned state gives
(Appendix~\ref{sec:si-channel})
\begin{subequations}\label{eq:speed-law}
\begin{equation}\label{eq:speed-law-v}
    \beta_{\rm eff}v^* = \mathcal T_s\lb 1 - \frac{v^*}{v_f}\rb - 2\frac{\mu(1 - v^*)}{\mu(1 + v^*)}e^{-\lambda\mu(1 - v^*)/v^*},
\end{equation}
\begin{equation}\label{eq:speed-law-coefficients}
    \mathcal T_s = \sinc\lb\frac{\alpha}{2}\rb,\
    \frac{2\mathcal T_s}{v_f} = 1 + \sinc\alpha + \frac{1 - \sinc\alpha}{\lambda\mu(1)},
\end{equation}
\end{subequations}
with the stall traction $\mathcal T_s$ and the free speed $v_f$ of the cell. If the cell travels much less than the
reach of a protrusion within its lifetime, $v^* \ll \lambda\mu(1)$, the last term of~\eqref{eq:speed-law-v} is
negligible, and the cell obeys a linear force-velocity relation. It slows as its protrusions live longer and as its
cone widens. A cell with finitely many protrusions fluctuates about $v^*$, and more so
with fewer protrusions (Fig.~\ref{fig:channel}(f)).

\subsection{The corner and finite-population noise}

A cell that reaches a corner comes to rest against the end wall with its polarization into it. Since the walls
only push, every polarization that points into the corner gives a steady state, $v^* = 0$ and
$\pi/2 \le \varphi^* \le \pi$ (Figs.~\ref{fig:model}(f) and~\ref{fig:corner}(d), band).

Toward the exit, the end wall of the corner acts like the end wall of a T-junction that is open on one side only. A cell
polarized into the end wall therefore leaves it toward the exit exactly where the pinned state of the T-junction is
unstable, at selectivities sharper than $\kappa_c$ (Fig.~\ref{fig:tjunction}(a)). Once it moves, the cell is in a channel. 
Its polarization turns from the wall toward the exit until it meets
a steady state of the channel (Fig.~\ref{fig:channel}(d)). This is the crabbing state
at the largest angle where one exists, and the aligned state otherwise (Fig.~\ref{fig:corner}(d), thick line). 
A cell that comes from the corner therefore crabs even where the aligned state is stable as well. 
The outcome at the corner changes only at the stability boundaries of the channel
(Fig.~\ref{fig:channel}(e)). The corner adds no critical selectivity of its own. 
The mean field predicts the behavior of the agent-based simulator with many protrusions. There the cell turns,
crabs or stays pinned at the predicted selectivities, and its polarization settles at the angle of the predicted steady
state (Fig.~\ref{fig:corner}(d), bottom).

We say that a cell is \emph{polarized into the corner}
when its polarization points between the end wall and the outer side wall, $\pi/2 \le \varphi \le \pi$. The two walls
then balance its traction, and the cell is at rest. At rest its protrusions pull symmetrically about the polarization,
so that the signal vanishes, $\Phi\lb 0, \varphi\rb = 0$. The mean field therefore predicts that a cell polarized into
the corner never leaves.

A cell with finitely many protrusions can leave. With $N$ protrusions every formation and release is a random
event. To investigate the role of this noise, we start
cells at the end wall and record in the agent-based simulator which way each leaves
(Fig.~\ref{fig:corner}(e--g)). Far from $\kappa_c$ most cells turn as quickly with few protrusions as with many
(Fig.~\ref{fig:corner}(e)). Closer to $\kappa_c$ the turn is slower, and with few protrusions many cells do not leave
by the exit (Fig.~\ref{fig:corner}(f)). Some stay at rest in the corner until the end of the run. In others the noise
turns the polarization across the corner, and the cell leaves by the incoming arm. 
At every $N$ the fraction of cells that leave by the exit drops
from near one to zero around $\kappa_c$, and the drop is sharper at larger $N$ (Fig.~\ref{fig:corner}(g), points).

To predict the spread, we expand about the mean field in the number of protrusions~\cite{vanKampen2007}.
At leading order, and averaged over many protrusion lifetimes, the polarization obeys the steering law
\begin{equation}\label{eq:steering}
    \dd{\varphi} = \frac{\Phi\lb v(\varphi), \varphi\rb}{\tau_{\rm eff}}\dd{t} + \sqrt{\frac{2D}{N}}\dd{W} ,
\end{equation}
where $v(\varphi)$ is the speed from the force balance~\eqref{eq:held}, $\tau_{\rm eff}$ is the polarization time
lengthened by the memory of the population, $D/N$ is the diffusion coefficient of the polarization and $W$ is a Wiener process.
Models of active particles and of cells postulate an equation of this form, in which a fixed coefficient aligns the
polarization with the velocity~\cite{Szabo2006,Dauchot2019,Baconnier2025}, whereas here the coefficient follows from the
protrusions.
The probability of leaving by the exit solves the backward equation of the steering law. It follows the simulator
at every $N$ (Fig.~\ref{fig:corner}(g), lines, Appendices~\ref{sec:si-finite-n} and~\ref{sec:si-outcome}). The same
equation gives the probability that a cell with few protrusions leaves the end wall of a T-junction, for each of the
three mechanosensors (Fig.~\ref{fig:tjunction}(b)).

The critical selectivity $\kappa_c$ of the mean field also describes a cell with few protrusions. The transition at
$\kappa_c$ then has a width that falls as $N^{-1/2}$, and within this width identical cells take different paths.

\subsection{Stiff and soft arms and the choice of path}\label{sec:slack-arm}

\begin{figure*}[htb]
\centering
\includegraphics[width=0.95\textwidth]{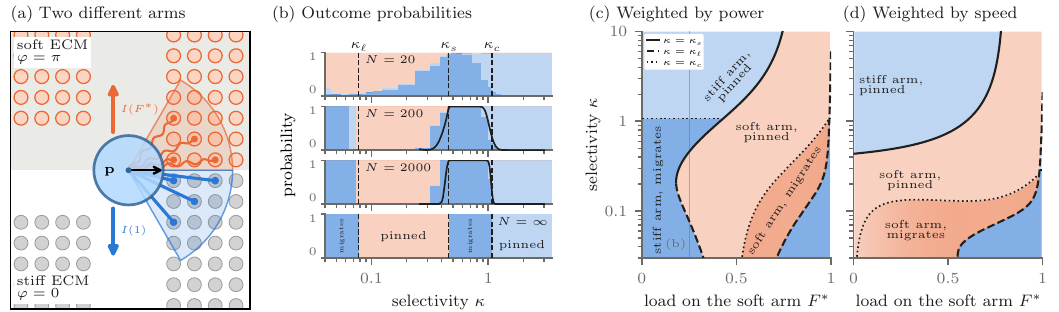}
\caption{A T-junction with one soft arm. (a) The cell at the end wall. The anchor
springs of the upper arm are much softer than the protrusion. A protrusion there settles below stall at the load
$F^*$ (orange, wavy), and one in the stiff arm stalls (blue). (b) The outcome for the power at $F^* = 0.25$. Blue:
 the cell turns toward the stiff arm. Orange: it turns toward the soft arm. Dark: it migrates in that arm. Light: it
 stays pinned. Bars: the agent-based simulator, 100 runs at each selectivity. Lines: the probability of migrating in
 the stiff arm at $N = 200$ and $2000$ from the backward equation of the steering law (Appendix~\ref{sec:si-outcome}), where the steering
 law holds. Dashed: the selectivities $\kappa_\ell$ and $\kappa_s$ at which the signal changes sign and the critical
 selectivity $\kappa_c$ of the stiff arm. (c, d) The outcome against $F^*$ and the selectivity for the power (c) and
 the contraction speed (d). Solid: $\kappa_s$. Dashed: $\kappa_\ell$. Dotted: the critical selectivity $\kappa_c$
 of the arm the cell turns into. Shading: the speed of a migrating cell in the channel of the arm it turns into, relative to
 a stiff channel, from zero (the shade of a pinned cell) to one (darkest). Grey line: the $F^*$ of (b). The release is catch-slip (Appendix~\ref{sec:si-units}). Parameters as in
Table~\ref{tab:si-parameters}.
}
\label{fig:soft-arm}
\end{figure*}

So far the two arms of the T-junction were mechanically identical. A matrix is rarely uniform. We therefore ask which arm
a cell turns into when one arm is softer than the other, and whether it then migrates in that arm. 
We place the cell at a T-junction with one soft arm, polarized into the
end wall (Fig.~\ref{fig:soft-arm}(a)). Since the arms are mechanically different, the protrusions in the two arms differ in influence and in
force. The difference in influence turns the polarization toward one arm. The difference in force makes the cell creep
along the end wall. Once the cell is in one arm, the results for the channel apply. 

In a soft arm the anchor springs are much softer than the protrusion, $k_a \ll k_P$. Its nodes move toward
the cell as the protrusions pull, and a protrusion in this arm settles below stall. In units of the stall force its load is
\begin{equation}\label{eq:soft-load}
    F^* = \frac{\gamma_Ev_0}{F_s + \gamma_Ev_0} ,
\end{equation}
which the drag $\gamma_E$ of the nodes sets (Appendix~\ref{sec:si-yielding-wall}). An arm with $F^* = 0$ is slack, and
one with $F^* = 1$ is stiff.

The two arms divide the cone into two halves, which compete for the polarization. The signal~\eqref{eq:varphi} 
is the weighted mean of the lever $\sin\theta$ over the protrusions. In the mean field each protrusion counts in proportion to its
influence~\eqref{eq:influence-def}. To leading order in $\varepsilon$ the signal of a cell at rest between the two arms is therefore
\begin{equation}\label{eq:two-halves}
    \Phi = \Phi_\alpha\lb\frac{I_{\rm soft} - I_{\rm stiff}}{I_{\rm soft} + I_{\rm stiff}}\rb ,
\end{equation}
where $I_{\rm soft} = I(F^*)$ and $I_{\rm stiff} = I(1)$ are the influences of a protrusion in each half and
$\Phi_\alpha = \lb 4/\alpha\rb\sin^2\lb\alpha/4\rb$.

The polarization turns toward the other arm where the signal~\eqref{eq:two-halves} changes sign. At a fixed load
$F^*$ the signal vanishes at the selectivity
\begin{equation}\label{eq:kappa-s}
    \kappa_s = \frac{X(F^*) - X(1)}{\ln\lsb\mu(F^*)/\mu(1)\rsb} .
\end{equation}
Above $\kappa_s$ the cell turns toward the half whose protrusions release more slowly. Below $\kappa_s$ it turns toward
the half whose protrusions settle at the larger mechanosensor, $X(F^*)$ or $X(1)$. If one half has both the slower release and the larger
mechanosensor, the cell turns toward it at every selectivity.

Equation~\eqref{eq:kappa-s} holds to leading order in $\varepsilon$, where every protrusion is at its quasi-steady
load. At very small $\kappa$ the signal follows only the protrusions with the largest mechanosensor, since the
weight~\eqref{eq:softmax} is exponential in it. If the mechanosensor is larger while a protrusion loads than at its
quasi-steady load, loading protrusions dominate the signal. We then keep the load $F(a)$ of a protrusion at
every age $a$. Its influence over its life is
\begin{equation}\label{eq:influence-life}
    \bar I = \int_0^\infty w\lb F(a)\rb\exp\lb -\int_0^a\mu\lb F(s)\rb\dd{s}\rb\dd{a} .
\end{equation}
With these influences the signal~\eqref{eq:two-halves} can vanish at a second selectivity
$\kappa_\ell < \kappa_s$, which solves $\bar I_{\rm soft} = \bar I_{\rm stiff}$.

Once in an arm, the cell migrates only at selectivities sharper than the critical selectivity $\kappa_c$ of
that arm. In the stiff arm this is the $\kappa_c$ of the T-junction. In the soft arm the
criterion~\eqref{eq:influence} takes the same form about the load $F^*$, with the contrast multiplied by $F^*$
(Appendix~\ref{sec:si-yielding-wall}).

The selectivities $\kappa_s$, $\kappa_\ell$ and $\kappa_c$ together determine the outcome. The cell turns toward
the stiff arm or the soft arm, and there it stays pinned or migrates. Figures~\ref{fig:soft-arm}(c) and
\ref{fig:soft-arm}(d) show these four outcomes in the plane of the load $F^*$ and the selectivity $\kappa$, for a cell
that senses power and for one that senses contraction speed. Which outcomes occur depends on the mechanosensor. A cell
that senses power migrates in the stiff arm over a wide range of selectivities. A cell that senses contraction speed
turns toward the soft arm at sharp selectivities and stays pinned there unless its selectivity is very sharp
(Fig.~\ref{fig:soft-arm}(d)). A cell that senses force turns toward the stiff arm and stays pinned in either arm (not shown).
The outcomes also depend on the release. If it is slowest at half the stall force, a protrusion in the soft
arm holds longer than one at stall. A cell that senses power then turns toward the soft arm at every selectivity above
$\kappa_\ell$, and a stiff wall no longer pins the cell.

The mean field also predicts the agent-based simulator. Figure~\ref{fig:soft-arm}(b) shows the outcomes for a cell
that senses power at $F^* = 0.25$. With many protrusions the simulator has the outcome of the mean field at each
selectivity, also at larger loads (Fig.~\ref{fig:soft-columns}). With few protrusions the transitions broaden, as at the corner. 
At $N = 20$ and $\kappa = \kappa_\ell$ about three protrusions carry the signal, which is then no longer an average, 
and the simulator does not follow the mean field there.

\section{Discussion}

A cell that crosses a matrix must choose between paths, and what decides its choice is still
unclear~\cite{Zanotelli2019}. We studied a minimal model in which each protrusion has one motor and one adhesion, a
minimal version of the molecular clutch~\cite{Chan2008,Bangasser2017,Prahl2020}. Even so the model produces a wide
range of behaviors, and it remains tractable for analysis. We studied a T-junction, a channel and a corner, and we identified two instabilities.
A cell pinned at a wall turns away through the turning instability, and a cell in a channel starts to crab through the
crabbing instability. At a junction of a stiff and a soft arm the selectivity $\kappa_s$ determines the arm the cell
turns into. The mean field gives a criterion for each of these in terms of the parameters of the model. The criteria hold for
any mechanosensor and any release of the adhesions. One can therefore predict how an agent-based model of this kind
behaves from its parameters, without simulating it. The predictions hold with as few as twenty protrusions, where the
transitions at $\kappa_c$ and $\kappa_s$ broaden.

The criteria compare the influences of protrusions, the product of weight and
lifetime~\eqref{eq:influence-def}. The mechanosensor sets the weights and the release of the adhesions sets the
lifetimes, and both change the behavior of the cell. With the same release the three mechanosensors lead to different
behaviors. A cell that senses force stays pinned. One that senses contraction speed turns into the soft arm and stays
pinned there. One that senses power migrates in the stiff arm over a wide range of selectivities
(Fig.~\ref{fig:soft-arm}(c,d)). With the same mechanosensor a release that is slowest at a smaller load changes the arm
the cell turns into. Which quantity the polarity signaling of a cell senses is not known, and neither is how a cell sets its
selectivity. A natural next step is to
coarse-grain the network that leads through Rac and Rho to the cytoskeleton~\cite{Kopfer2018,Buttenschoen2020} and to
derive the weight~\eqref{eq:softmax} and its selectivity from it.

Our model makes qualitative predictions. First, adhesion reinforcement hinders the turn away from a stiff wall. Reinforced adhesions
release more slowly as their load approaches stall~\cite{Elosegui-Artola2016,Andreu2021}, so that the release is
catch-like there. The stalled protrusions then gain influence, whatever the mechanosensor. We therefore predict that
weakening reinforcement helps cells turn away from stiff walls. Second, the turn is fastest at an intermediate selectivity (Fig.~\ref{fig:tjunction}(a)),
whereas the selectivity does not change the speed of a cell aligned with its channel. Third, identical cells can take
different paths near $\kappa_c$ (Fig.~\ref{fig:corner}(e--g)). The range of selectivities over which this occurs widens
as the number of protrusions falls.

Experiments on decisions in confinement mostly offer the cell arms that differ in
width~\cite{MakErickson2014,Paul2016,Zanotelli2019} or hydraulic resistance~\cite{Zhao2019}. Our results suggest a different
comparison. Consider a junction whose arms differ only in stiffness. Such a junction might be built in collagen
microtracks, whose walls the cells probe, adhere to and deform~\cite{Mosier2019,Zanotelli2019}. The arm a cell turns
into would then indicate what its protrusions sense. A cell that senses force would turn into the stiff arm at sharp
selectivities, and one that senses contraction speed into the soft arm. A cell that senses power would turn into the
stiff arm if the soft arm carries little load, and into the soft arm if its load is close to stall.

How a mesenchymal cell such as a fibroblast finds an open path through a matrix remains an open problem. Our
results show that a competition among protrusions that sense the matrix as they pull is sufficient for a cell to turn
away from walls and to choose between arms. Which mechanosensor and which selectivity such cells use remains to be
measured.

\enlargethispage{20pt}

\ethics{This work did not require ethical approval from a human subject or animal welfare committee.}

\competing{The authors declare no conflicts of interest.}

\dataccess{Code on github \textcolor{red}{Add link}.}

\aiuse{The authors used AI tools for language editing purposes, and an AI coding assistant (Anthropic's Claude) to help write and refine the Python code used to generate the figures. All final content, arguments, and conclusions remain the sole responsibility of the authors.}

\aucontribute{}

\funding{}

\ack{}

\printbibliography

%

\end{document}